%% file: main.tex
\pdfoutput=1
\documentclass[11pt]{article}
\usepackage[font=libertinus,citestyle=numeric]{kurbanlab}
\usepackage{needspace}
\input{affiliations}
\DeclareSIUnit{\angstrom}{\text{\AA}}
\title{Reusable density control for inverse materials design with materials language models}
\RunningTitle{MatTune for density control in inverse materials design}
\Author{Can Polat}{tamu}
\Author[corresponding=kurbanm@ankara.edu.tr]{Mustafa Kurban}{tamuq,ankara}
\Author{Erchin Serpedin}{tamu}
\Author[corresponding=hkurban@hbku.edu.qa]{Hasan Kurban}{hbku}
\CodeURL{https://github.com/KurbanIntelligenceLab/MatTune}

\begin{document}
\maketitle
\begin{abstract}
Materials screening requires several chemically distinct candidates that meet a design requirement, so that further calculations can assess their suitability for an application. We introduce MatTune, a compact materials language model with 5.2 million neural parameters. MatTune combines density-conditioned generation guided by remaining mass and charge balance with optional bounded changes to integer atom counts. At fixed cell volume, these changes have a calculable effect on density, allowing the method to retain qualifying proposals and correct others while checking charge balance, electronegativity ordering and volume per atom. Before count correction, MatTune supplied 37.46 distinct screened formulas per 64 attempts across ten requested densities, nearly twice the 19.13 supplied by a 61.6-million-parameter density-conditioned baseline. Applying the same correction to both generators increased these yields to 42.53 and 32.47, respectively. Allowing paired count changes increased shortlist yield by 4.16\% for MatTune over single-count correction while improving density accuracy. These results show how bounded composition changes can turn generated proposals into a larger set of targeted, chemically screened options for structural assessment.
\end{abstract}
\printkeywords

\input{introduction}
\input{methods}
\Needspace{7\baselineskip}
\input{results}
\input{discussion}

\section*{Data availability}
MP-20 is publicly distributed with CDVAE. Structures originate from the Materials Project. Numerical data from the experiments are available in the project repository at  \url{https://github.com/KurbanIntelligenceLab/MatTune}.

\section*{Code availability}
The MatTune code and implementation, including model training and evaluation scripts, are available at \url{https://github.com/KurbanIntelligenceLab/MatTune}.

\section*{Author contributions}
C.P. developed and implemented the methodology and software, performed the computational analyses, prepared the visualizations, and wrote the initial draft of the manuscript. M.K. supervised the research, evaluated and validated the materials-science aspects of the study, contributed to the interpretation of the data and results, and reviewed and edited the manuscript. E.S. provided resources, contributed to the supervision of the research, and reviewed and edited the manuscript. H.K. contributed to the supervision of the research, interpretation of the results, and review and editing of the manuscript. All authors reviewed and approved the final manuscript.

\section*{Competing interests}
The authors declare no competing interests.

\section*{Funding}
This research received no specific grant from any funding agency.

\setlength{\bibsep}{0pt}
\renewcommand{\bibfont}{\footnotesize}
\bibliography{references}
\clearpage
\appendix
\renewcommand{\thesection}{S\arabic{section}}
\renewcommand{\thetable}{S\arabic{table}}
\renewcommand{\theequation}{S\arabic{equation}}
\renewcommand{\theHtable}{supp.\arabic{table}}
\renewcommand{\theHequation}{supp.\arabic{equation}}
\small
\captionsetup[table]{font={footnotesize,color=kilslate}}
\renewcommand{\arraystretch}{1.02}\setlength{\intextsep}{8pt}
\input{supplementary_results}
\end{document}

%% file: affiliations.tex
\DeclareAffiliation{hbku}{%
  College of Science and Engineering, Hamad Bin Khalifa University, Doha, Qatar}

\DeclareAffiliation{tamu}{%
  Department of Electrical and Computer Engineering,
  Texas A\&M University, College Station, TX, USA}

\DeclareAffiliation{iub}{%
  Luddy School of Informatics, Computing, and Engineering,
  Indiana University Bloomington, Bloomington, IN, USA}

\DeclareAffiliation{tamuq}{Department of Electrical and Computer Engineering, Texas A\&M University at Qatar, Doha, Qatar}
\DeclareAffiliation{ankara}{Department of Prosthetics and Orthotics, Ankara University, Ankara, Turkey}

%% file: introduction.tex
\section{Introduction}
\label{sec:intro}

Consider a materials scientist looking for a lighter material for a component of fixed volume. Lightweight materials selection must account for spatial constraints together with mechanical requirements~\citep{wanner2010minimum}. For a fixed volume, a mass limit sets a maximum density. A counterweight poses the converse problem. It must supply a specified mass in a limited space, so the available volume sets a minimum density. A denser material allows the same counterweight to occupy less space. Several compositions may meet either requirement, but the scientist still needs to evaluate their mechanical strength and structural stability. Evaluations of material generators likewise examine diversity and predicted stability to assess their usefulness for inverse design~\citep{new2023diversity}. A useful generator for this task would supply several chemically distinct candidates that meet the density requirement, giving the scientist alternatives to carry into more detailed calculations or experiments.

\begingroup
Inverse materials design seeks atomic structures with specified functional properties~\citep{zunger2018inverse}. Target-driven search also appears in quantum control, where multi-fidelity Bayesian optimization has been used to design fields that drive a system toward a desired quantum state, including cases where gradient-based searches struggle to converge~\citep{lazin2023control}. In molecular data analysis, Bayesian optimization can tune the hyperparameters of feature-selection methods~\citep{yang2024selection}. Generative models offer a way to propose materials beyond a fixed database by learning from crystallographic data~\citep{gruver2024finetuned}, and property conditioning directs those proposals toward numerical requirements~\citep{chen2024mattergpt}. In our screening task, meeting the density requirement is only part of the decision. The range of compositions retained after targeting also matters, motivating studies of diversity under reward-driven optimization~\citep{xu2025plaidplusplus}.
\endgroup

MatterGen supports property conditioning by fine-tuning a crystal diffusion model~\citep{zeni2025mattergen}. Transformer language models trained on sequences of element symbols can generate inorganic compositions~\citep{fu2023material}. CrystaLLM learns autoregressive distributions over CIF text~\citep{antunes2024crystallm}, while CrystalFormer uses space-group information in autoregressive crystal generation~\citep{cao2024crystalformer}. CrystaLLM-$\pi$ supplies continuous properties through its attention mechanism~\citep{bone2026crystallm}. Materials foundation-model benchmarks also distinguish numerical accuracy from output validity and cross-prompt consistency~\citep{polat2026scalar}. A density match alone does not determine whether the composition passes chemical screens, and repeated formulas add no new choices to a shortlist. How many distinct, screened formulas can a fixed proposal budget provide?

We introduce MatTune, a compact, density-conditioned materials language model that uses the explicit relation between cell volume, atom counts and mass to increase the number of screened choices. The model proposes a unit cell and composition. We retain proposals that qualify and search a bounded set of count changes for those that miss the density requirement or fail a screen. Holding cell geometry and element identities fixed makes the effect of each edit on density directly calculable. We evaluate requests for a particular density within a 10\% tolerance on either side of each target. The experiments test how much this correction adds, whether paired count changes improve on single-count edits, and how the two generators compare before and after correction.
\begin{enumerate}[leftmargin=*,topsep=4pt,itemsep=2pt,parsep=0pt]
\item \textbf{MatTune and bounded count correction.} We use calculable density changes and chemical screens to recover qualifying compositions from generated proposals, while retaining those that already qualify. A deterministic search over single-count and paired-count edits returns at most one candidate per proposal.
\item \textbf{More screened choices for low and high densities.} Controlled comparisons on identical proposals establish the gain from count correction and the added benefit of paired edits. We give CrystaLLM-$\pi$ the same proposal budget and count search at ten density requests, with density accuracy, chemical variety and search cost reported alongside yield.
\item \textbf{Mass feedback in a compact language model.} As MatTune samples each element and count, it tracks the remaining mass and scores possible completions for charge balance and agreement with the cell volume.
\end{enumerate}

%% file: methods.tex
\section{Methods}
\label{sec:methods}

\begin{figure}[!htbp]
 \centering
 \includegraphics[width=\linewidth]{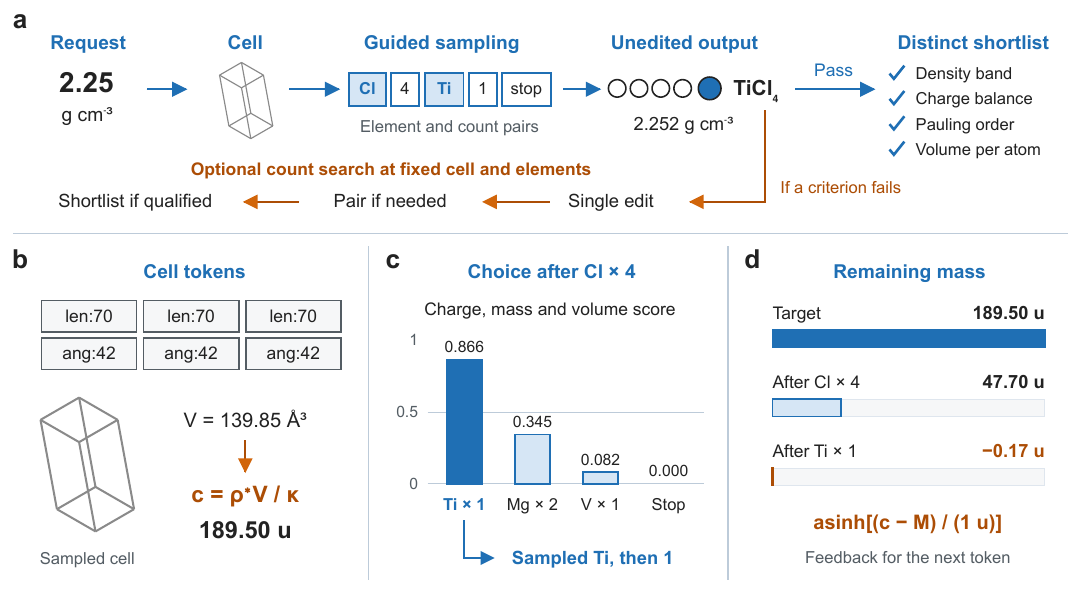}
 \caption{\textbf{MatTune generation and optional count correction.} \textbf{a}, A density-conditioned proposal is retained when it already satisfies the request and screens. Otherwise, bounded single-count edits and a paired-count fallback search for a qualifying formula at fixed cell and element identities. \textbf{b}, Cell closure fixes volume $V$, converting requested density $\rho^\star$ into target mass $c$ in atomic mass units. Length and angle token suffixes are bin identifiers, not physical dimensions. \textbf{c}, After four Cl atoms, the bars show the joint charge, mass and volume score for the three highest-scoring elements at their best counts and for stopping. These scores enter the logits before sampling. \textbf{d}, The remaining mass updates after each completed element--count pair. The unedited TiCl$_4$ proposal at 2.25~g\,cm$^{-3}$ exceeds the target mass of 189.50~u by 0.17~u. All atomic motifs are schematic and do not represent generated atomic positions.}
 \label{fig:overview}
\end{figure}

MatTune has two stages, density-conditioned generation and bounded count correction. The six-layer autoregressive materials language model receives the requested density and generates cell lengths and angles followed by elements and integer counts. The mass still required after each element--count pair guides the next choice (Section~\ref{sec:guidance}). When enabled, a deterministic correction then searches nearby counts, keeping the proposed cell and element identities fixed. Each output is a composition--cell candidate for subsequent atomic placement and structural assessment. The correction preserves candidates that already meet the request and chemical screens, and returns at most one candidate per neural proposal. Figure~\ref{fig:overview}a--d shows the workflow, cell-to-mass conversion, element selection and mass-budget feedback, respectively.

\begingroup

\subsection{Data, representation and training}
\label{sec:methods_data}

We use the MP-20 dataset splits distributed with the Crystal Diffusion Variational Autoencoder (CDVAE)~\citep{xie2022cdvae}, originating from the Materials Project~\citep{jain2013materialsproject}. The canonical splits contain $27{,}136$ training, $9{,}047$ validation, and $9{,}046$ test records. Preprocessing retains $26{,}910$ valid training records containing explicit cell parameters, recognized chemical elements, and integer multiplicities, verifying that crystallographic information file (CIF) strings do not duplicate across splits.

The custom serializer converts periodic crystals into token sequences comprising six structural markers, three cell lengths, three cell angles, and alphabetically ordered element--count pairs. Over an $884$-token vocabulary ($6$ markers, $94$ elements, $16$ counts, $512$ length bins, and $256$ angle bins quantized over $[2,46]$~\unit{\angstrom} and $[5,175]^\circ$), the longest training sequence spans $26$ tokens. We sample at most six elements. Multiplicities exceeding sixteen are clipped to $16$, affecting $39$ training records, while atomic coordinates are deliberately omitted. The triclinic cell volume follows from its lengths and angles.
\begin{equation}
 V=abc\sqrt{1-\cos^2\alpha-\cos^2\beta-\cos^2\gamma
                 +2\cos\alpha\cos\beta\cos\gamma}.
 \label{eq:cell_volume}
\end{equation}
Sequences with a nonpositive radicand in Eq.~\eqref{eq:cell_volume} are rejected. For atom counts $k_j$ and atomic masses $m_j$ in atomic mass units, the formula mass is $M=\sum_j k_jm_j$. With $V$ in \unit{\angstrom\cubed}, the density is $\rho = \kappa M / V$ in \unit{\gram\per\centi\metre\cubed}. For these units, $\kappa=1.66053906660$.

The autoregressive decoder uses the transformer architecture~\citep{vaswani2017attention}, with $6$ layers, $8$ attention heads, hidden dimension $256$, feed-forward dimension $1{,}024$, learned positional embeddings, causal masking, and zero dropout ($5{,}199{,}732$ parameters including both density and remaining-mass embeddings). Models are trained for $6{,}000$ steps using AdamW~\citep{loshchilov2019adamw} (batch size $128$, peak learning rate $3\times10^{-4}$ with $300$ linear warmup steps, gradient norm clipping at $1.0$, $\beta_1=0.9$, $\beta_2=0.999$, $\epsilon=10^{-8}$, and weight decay $0.01$). Training examples are drawn with replacement, optimizing teacher-forced next-token cross-entropy over padded sequence batches. For 800 further steps, we weight the cell, element and stoichiometry losses using 6,307 training records that balance charge under the most frequent nonzero oxidation state of each element (Supplementary Section~S1).

For the density-conditioned model, we compute each example's density from its encoded cell and counts, standardize it using the training-set mean and standard deviation, and map it through a learned linear embedding added to the first token. Sampling replaces that scalar with the requested density. The embedding adds 256 parameters to the backbone. Unless stated otherwise, reported results are means over three independent runs. Our models are trained independently for each run. The fitted composition preferences are shared across runs. The external comparison instead uses independent sampling runs from one released model. The same trained weights serve all ten requests.
\endgroup
\subsection{Correcting atom counts at fixed volume}
\label{sec:methods_shortlist}

The cell fixes the mass required by the request, so a change to an atom count has a known effect on density. The same counts determine whether oxidation states can balance the formula's charge. This makes bounded count changes a direct way to search for candidates meeting both requirements. For atomic masses $m_j$, count changes $\Delta k_j$ and cell volume $V$,
\begin{equation}
\Delta\rho=\frac{\kappa}{V}\sum_j m_j\Delta k_j.
\label{eq:count_density}
\end{equation}
Equation~\eqref{eq:count_density} computes the density change without a learned property predictor. For example, removing one oxygen atom from a 100~\unit{\angstrom\cubed} cell lowers its density by about 0.266~g~cm$^{-3}$. Whether the resulting formula is retained depends on the screens and the requested density.

For either generator, we hold each proposed cell and its element identities fixed. A candidate within 10\% of the request that passes all three screens is retained. For a decoded candidate that does not qualify, we try adding or removing one or two atoms of one existing element. Among edits that improve density error and pass the screens, we select the closest to the request, even if it remains outside the band. If the resulting candidate still does not qualify, we try changing two distinct counts from the original proposal, by at most two atoms each and three atoms in total. A paired edit must improve on the current candidate, reach the density band and pass all screens. We resolve ties by the smallest total edit and then lexicographic order of the element changes. Counts must stay positive. For $E$ elements we consider at most $4E$ single edits and $12\binom{E}{2}$ paired edits before filtering. Each attempt contributes at most one candidate. We compare the single-count rule and the rule with the paired fallback on identical proposals, with no tokenizer limits on edited counts.

A qualifying formula admits a neutral assignment of oxidation states under SMACT that also satisfies Pauling electronegativity ordering~\citep{davies2019smact}. To pass the packing screen, the generated cell must have a volume per atom within the training-reference window of 8.919--46.302~\unit{\angstrom\cubed}. We apply all three screens to every comparison method. Algorithm~\ref{alg:counts} summarizes the correction order.

\begin{algorithm}[htbp]

\caption{Post-sampling count correction for either generator, one candidate per proposal}
\label{alg:counts}
\begin{algorithmic}[1]
\Require Proposed cell and formula $x$, density request $\rho^\star$
\State If decoding failed, record a miss and return no candidate
\State $y\gets x$
\If{$x$ is outside the density band or fails a screen}
\State Search single-count edits of $x$ under the stated bounds
\State Set $y$ to the closest screened edit improving density error, if one exists
\If{paired edits are enabled and $y$ still fails the density band or one of the screens}
\State Search paired-count edits of $x$ under the stated bounds
\State Set $y$ to the closest screened edit in the band improving on $y$, if one exists
\EndIf
\EndIf
\State \Return $y$
\end{algorithmic}
\end{algorithm}

\subsection{Proposal budgets and comparison methods}
\label{sec:methods_evaluation}

We use ten point requests (1.625, 2.25, 3.25, 4.75, 5.35, 6.75, 8.5, 11, 15 and 19~g~cm$^{-3}$). These requests test interpolation between development densities. Tolerance windows can overlap, and overlap with the external training data is unknown. A formula qualifies if its density is within 10\% of the request and all three screens pass. Within each consecutive batch of 64 attempts we count distinct reduced formulas, obtained by dividing integer counts by their greatest common divisor. Failed draws and duplicates consume attempts. We average equally over targets and report means and sample standard deviations across replicates.

MatTune samples each token from the softmax distribution over all tokens allowed by the grammar after applying the guidance scores. We used temperature 1 with no top-$k$ or nucleus truncation, retries or reranking. For the controlled count-correction comparison, each training seed supplies 256 attempts at each request, giving 7,680 proposals and 120 batches of 64. Both correction rules operate on these identical proposals, with the rules fixed before sampling. We report density hits before chemical screening and mean absolute error over decoded proposals. For each correction policy, we also measure the smallest absolute density error among its decoded outputs in each consecutive group of 16 attempts.

{For an external comparison we used the \href{https://huggingface.co/c-bone/CrystaLLM-pi_density/tree/2c09242c92e915f15b5c04a03f3b81350eda4ca4}{released density-conditioned CrystaLLM-$\pi$ checkpoint}. We supplied each requested density and fixed its energy-above-hull input at 0~eV per atom, leaving composition and space group unspecified. We kept the released sampling settings and accepted all draws for scoring, with no retries or reranking. Each sampling run provided four batches of 64 per request. We computed the external density from the composition at the atomic sites and volume of the generated, unrelaxed cell, then applied the same three screens. Both generators received the same optional post-sampling search.}

The external comparison therefore evaluates a complete workflow at an equal proposal budget. Our correction searches additional count alternatives internally and uses the chemical screens when selecting an edit. CrystaLLM-$\pi$ also generates atomic coordinates and uses its own pretraining data and architecture. 

Strict chemistry requires all three screens plus charge balance under common oxidation states from pymatgen. Strict yield counts distinct in-band formulas passing these checks. We used this check for model selection but excluded the table from fitting, sampling and edit selection. Our prespecified primary test compares unedited strict chemistry pass rates at the four lowest requests, counting all attempts regardless of density or repetition. We estimate a conditional 95\% interval by resampling batches within each generator, request and replicate (Supplementary Section~S2).

\subsection{Mass budgeting and composition guidance}
\label{sec:guidance}

During generation, a completed cell of volume $V$ sets the target formula mass $c=\rho^\star V/\kappa$ in atomic mass units. After each element--count pair is generated, its contribution updates the accumulated mass $M_{<t}$. MatTune adds a learned vector scaled by $h_t$ to the current token embedding. For the signed mass $R_t$ remaining before decision $t$, we use
\begin{equation}
 R_t=c-M_{<t},\qquad h_t=\operatorname{asinh}\!\left(\frac{R_t}{1~\mathrm{u}}\right).
 \label{eq:materials_budget}
\end{equation}
For example, a 100~\unit{\angstrom\cubed} cell at 3~g~cm$^{-3}$ requires 180.7~u. If one calcium atom (40.1~u) has been emitted, 140.6~u remain.

An expected mass for the next element alone cannot fix the final mass because the model still has to choose its multiplicity and when to stop. Several choices can supply nearly the same mass. MatTune scores counts by their effects on mass and charge and looks ahead one or two pairs for a neutral completion near the target mass. A further score favors charge balance and agreement between the volume predicted from the composition and the sampled volume. It uses an element's best allowed count, the proposed count at a count decision, or the current formula at a stop decision. These preferences change token probabilities during sampling (Figure~\ref{fig:overview}c and Supplementary Section~S1).

\subsection{Use of large language models}
\label{sec:methods_llm}

Large language models assisted drafting, copy editing, formatting, code development, experiment execution, literature organization, and verification. The authors remain responsible for reviewing and verifying all scientific statements, proofs, analyses, code, figures, tables, references, and results, and for the manuscript's content.

%% file: results.tex
\section{Results}
\label{sec:results}

\subsection{MatTune generates more distinct screened formulas before count correction}
\label{sec:shortlist}

Before count correction, MatTune supplied nearly twice as many distinct screened formulas per 64 attempts as CrystaLLM-$\pi$ (37.46 versus 19.13). MatTune increased this yield to 42.53 by correcting the same proposals. Each attempt still contributed at most one formula, so the gain came from recovering qualifying compositions within the fixed proposal budget.

\begin{figure}[!htbp]
\centering
\includegraphics[width=\linewidth]{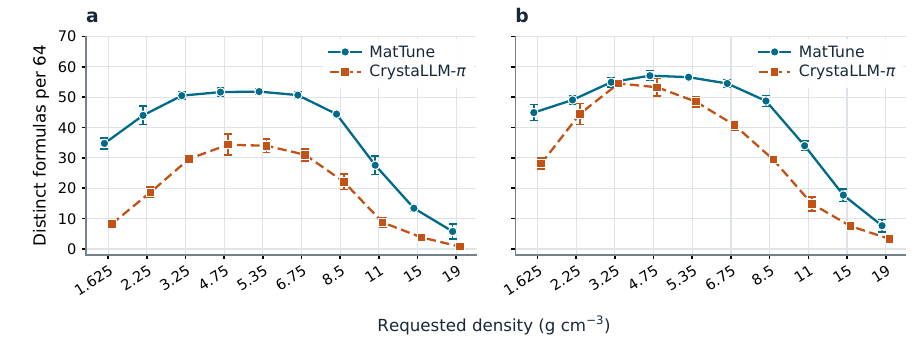}
\caption{\textbf{Distinct screened formulas at each requested density.} \textbf{a}, Unedited proposals. \textbf{b}, The same proposals after single-count search with paired fallback. Each batch contributes the number of distinct reduced formulas within 10\% of the request that pass charge, electronegativity and packing screens. Each point averages four batches of 64 attempts per replicate and then three replicates. Bars show the sample standard deviation across replicates.}
\label{fig:shared}
\end{figure}

Table~\ref{tab:shortlist} compares MatTune and CrystaLLM-$\pi$ at ten requested densities, with 256 attempts per replicate at each density. The external comparator supplied 32.47 distinct screened formulas per batch after the same search. MatTune supplied a larger mean shortlist in each replicate and at each request averaged over replicates both before and after correction (Figure~\ref{fig:shared}).

On the separate development requests, adding remaining-mass feedback raised the unedited density hit rate from 43.01\% to 84.95\% but lowered the strict chemistry pass rate from 17.99\% to 12.54\%. With chemical weighting and guidance, the full model reached 88.54\% and 40.31\%, respectively (Supplementary Table~\ref{si:development}).

\begin{table}[!htbp]
\centering
\caption{Distinct screened formulas within 10\% of the requested density per 64 attempts. Each replicate averages ten requests. Hits count all in-band attempts. Yield counts distinct reduced formulas passing the three screens. Strict yield adds common-state charge balance. Mean absolute errors (g\,cm$^{-3}$) use decoded draws or the closest of 16. Paired search includes single edits. Values are means $\pm$ sample standard deviations across three replicates.}
\label{tab:shortlist}
\begingroup\footnotesize
\setlength{\tabcolsep}{3pt}
\begin{tabular*}{\linewidth}{@{\extracolsep{\fill}}llrrrrr@{}}
\toprule
Generator & Search & Hits (\%) & Yield & Strict yield & MAE & Best of 16\\
\midrule
MatTune & None & $89.52\pm0.19$ & $37.46\pm1.24$ & $26.47\pm0.86$ & $0.3503\pm0.0069$ & $0.0130\pm0.0026$\\
CrystaLLM-$\pi$ & None & $65.10\pm0.16$ & $19.13\pm0.41$ & $9.94\pm0.64$ & $0.5937\pm0.0165$ & $0.0481\pm0.0029$\\
\midrule
MatTune & Single & $92.90\pm0.41$ & $40.83\pm1.03$ & $27.49\pm0.65$ & $0.3184\pm0.0107$ & $0.0121\pm0.0022$\\
CrystaLLM-$\pi$ & Single & $76.69\pm0.38$ & $27.56\pm0.46$ & $11.73\pm0.71$ & $0.5065\pm0.0147$ & $0.0377\pm0.0033$\\
\midrule
MatTune & Paired & $93.85\pm0.43$ & $42.53\pm1.04$ & $27.91\pm0.49$ & $0.3076\pm0.0093$ & $0.0117\pm0.0024$\\
CrystaLLM-$\pi$ & Paired & $82.68\pm0.56$ & $32.47\pm0.78$ & $13.55\pm0.93$ & $0.4780\pm0.0150$ & $0.0335\pm0.0028$\\
\bottomrule
\end{tabular*}
\endgroup
\end{table}

\begin{samepage}
To understand the shortlist difference, we separated density matching from the subsequent screens. Before correction, MatTune and CrystaLLM-$\pi$ reached the density band 6,875 and 5,000 times, respectively, out of 7,680 attempts. Of those candidates, 4,674 and 2,308 passed all three screens. Counting distinct formulas within each batch gave 4,495 and 2,296 shortlist entries across the 120 batches. MatTune had 179 within-batch repeats and 22 failed draws. CrystaLLM-$\pi$ had 12 repeats and four failed draws.
\end{samepage}

\subsection{Paired count changes improve shortlist yield}
\label{sec:count_confirmation}

A single-count edit can bring a proposal closer to the requested density yet leave it outside the accepted band or unable to pass the screens. Both correction rules receive identical proposals and preserve candidates already meeting the request and screens. Adding the paired fallback increased mean shortlist yield by 4.16\% for MatTune, from 40.83 to 42.53 distinct formulas per 64 attempts. Best-of-16 absolute density error fell from 0.0121 to 0.0117~g~cm$^{-3}$. CrystaLLM-$\pi$ gained more from the fallback, rising from 27.56 to 32.47 formulas per 64. Supplementary Section~S2 reports the individual targets and training seeds and records the external checkpoint and sampling settings.

Changing counts alters chemical stoichiometry as well as mass. To test whether the gain survives another chemical criterion, we required charge balance using only each element's common oxidation states. This additional criterion was withheld from edit selection. Mean distinct qualifying formulas increased from 27.49 with single-count correction to 27.91 with the paired fallback for MatTune. For CrystaLLM-$\pi$, strict yield rose from 9.94 before correction to 13.55 after paired search, even as the fraction passing strict chemistry regardless of density fell from 27.12\% to 23.98\%.

Together, the two stages examined 99,055 alternative count assignments for MatTune and 190,716 for CrystaLLM-$\pi$ (Supplementary Section~S3).

\subsection{Chemical screening at low density}

At the four lowest requests, 1,940 of 3,072 unedited MatTune attempts (63.15\%) passed strict chemistry, compared with 1,569 of 3,072 (51.07\%) for CrystaLLM-$\pi$. The difference was 12.08 percentage points (conditional 95\% interval 9.90 to 14.26). Requiring density agreement as well and counting each reduced formula once per batch gave 36.46 versus 16.35 strict entries per 64.

\subsection{Density error across requests}

\begin{figure}[!htbp]
\centering
\includegraphics[width=\linewidth]{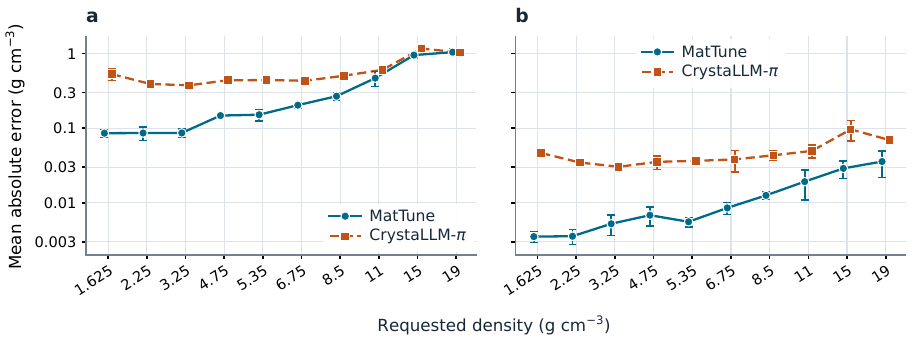}
\caption{\textbf{Density error before count correction or chemical screening.} \textbf{a}, Mean absolute difference between requested and decoded density. \textbf{b}, Mean of the smallest absolute difference in each consecutive group of 16 attempts. Every group contained a decoded output. Points and bars show the mean and sample standard deviation across three replicates, each with 256 attempts per request. Both vertical axes use a logarithmic scale.}
\label{fig:error}
\end{figure}

For unedited proposals, MatTune had lower mean absolute error at nine of the ten requests and lower mean best-of-16 error at all ten (Figure~\ref{fig:error}). At 19~g\,cm$^{-3}$, CrystaLLM-$\pi$ reached the band on 639 of 768 attempts compared with 635 for MatTune, with mean absolute errors of 1.0412 and 1.0471~g\,cm$^{-3}$, respectively. Neither generator supplied a strict in-band formula at this request under any search condition.

%% file: discussion.tex
\section{Discussion}
\label{sec:discussion}

MatTune turns more of a fixed set of generated proposals into distinct, screened choices for the materials scientist. The advantage over CrystaLLM-$\pi$ is already present before correction. The comparison on identical proposals shows that paired edits recover additional candidates beyond the single-count rule.

MatTune takes advantage of information already explicit in the representation. Once the cell is generated, an atom-count change has a calculable effect on mass density. Counts also determine the stoichiometric combinations admitted by charge balance. Searching a bounded set of edits lets the procedure use both relations while preserving proposals that already qualify. The gain from paired over single edits also remained under a common-oxidation-state screen withheld from edit selection, showing that the gain extends beyond the screening rule used to choose edits.

The two uses of the mass budget address different stages of generation. The remaining mass guides element and count choices while the formula is incomplete. Count correction uses the completed formula and actual counts to choose a screened candidate.

The benchmark measures composition and cell proposals at a fixed number of neural draws. MatTune uses 91.6\% fewer neural parameters than the released CrystaLLM-$\pi$ density model (5.2 million versus 61.6 million). Our search incurs additional chemical checks, and MatTune scores possible completions during sampling. CrystaLLM-$\pi$ additionally generates coordinates and uses a different training corpus and model architecture. The evidence supports the observed shortlist advantage under these conditions, without establishing a speed advantage or isolating the effect of any single component.

Charge balance, electronegativity ordering and volume per atom provide composition-level screening, while atomic arrangement, relaxed density, thermodynamic stability and strength require further calculations. For geometric generation, RADII evaluates local bonding and global positional fidelity separately across nanoparticle sizes~\citep{polat2026radii}. At three development densities, 18 of 36 unedited MatTune proposals and 23 of 36 CrystaLLM-$\pi$ proposals met the convergence, geometry and density criteria after identical placement rules and CHGNet relaxation~\citep{deng2023chgnet}. All 36 external proposals passed when initialized with their generated coordinates (Supplementary Section~S4). Edited formulas require fresh placement and assessment. The present contribution is to give that assessment more distinct, screened compositions to work with, using bounded count changes whose effects on density can be calculated directly.

%% file: supplementary_results.tex
\newcommand{\piModel}{CrystaLLM-$\pi$}
\newcommand{\densunit}{\ensuremath{\mathrm{g\,cm^{-3}}}}
\section{Training and guidance during generation}

\textbf{Training data and optimization.} We fitted MatTune to 26,910 MP-20 training records. The training labels are standardized densities of the encoded cells and counts. The 5,199,732 initial network parameters include the density embedding and a zero-initialized vector for remaining mass.

We trained with masked next-token cross-entropy and teacher forcing for 6,000 steps, then continued for 800 steps with the chemical weighting and three additional count coefficients described below. We used FP32, batches of 128 with replacement, zero dropout, gradient clipping at norm 1 and AdamW ($\beta_1=0.9$, $\beta_2=0.999$, $\epsilon=10^{-8}$, weight decay 0.01). The learning rate rose linearly to $3\times10^{-4}$ over 300 steps and remained constant. We reset the optimizer for the second stage, with 40 warmup steps to $6\times10^{-5}$ for the network and 0.01 for the count coefficients. We used the final checkpoint of each stage.

\textbf{Chemical weighting.} For each element we took its most frequent nonzero oxidation state from the ICSD 2024 common-state file in SMACT 4.0.0. In 6,307 records all states were available and the sum of count times state was zero. We sampled all rows. Within each of three decision families, eligible tokens received weight equal to the ratio of all to eligible tokens in that family. Other rows received zero weight for these decisions. The families were the six cell parameters, element identity conditional on continuing, and the count and stop/continue decisions. The first element is mandatory. One training sequence had a seventh element, whose masked identity contributed no gradient.

For a pending element with mass $m$ and state $z$, let $M$ and $Q$ denote the mass and formal charge of the completed pairs, and $c$ the target cell mass. At each count $n=1,\ldots,16$ we add a learned linear combination of $a_n$, $b_n$ and $a_nb_n$ to its logit, with
\begin{equation}
 a_n=\left(1+\frac{|M+nm-c|}{0.1c}\right)^{-1},\qquad b_n=(1+|Q+nz|)^{-1}.
\end{equation}
The coefficients start at zero and are shared across counts. An unknown state sets $b_n=0$.

\textbf{Possible completions.} For each allowed next token, we consider completions with one or two more element--count pairs, respecting a pending element, distinct species and a six-element limit. At each horizon we record whether a neutral completion falls in the density band and its best precision $p=\max(0,1-|M_{\rm end}-c|/(0.1c))$, where $M_{\rm end}$ is the completed mass. Stopping uses the current formula in the one-pair channels. Unavailable completions give zero evidence. Two sets of four weights score element/stop and count decisions separately. We add these scores to the neural logits before normalization.

We fitted the eight weights $W$ by L-BFGS on eligible training prefixes, using a uniform reference over legal tokens. We minimized the summed masked negative log likelihood plus $\|W\|^2/2$ and a ranking loss. Each legal neutral sequence was compared with all single-count substitutions for which both masses lie within 10\% of their midpoint. With this midpoint as the target, the loss for each pair was $\log(1+\exp(-\Delta))$, where $\Delta$ is the difference in summed selected scores through stop, true minus substituted. We averaged over substitutions within a crystal and summed across crystals.

\textbf{Final element.} A separate fit compared the true last element with the closest unused substitute in mass for which no count could balance the formula within the midpoint band. With precision differences $x$ from 6,306 pairs, we minimized $\sum_x\log(1+\exp(-wx))+w^2/2$ for $w\geq0$ and added $w$ to the one-pair precision weight for element and stop decisions.

\textbf{Charge uncertainty and volume.} We also allowed multiple possible oxidation states, retaining nonzero states with more than five ICSD reports and normalizing frequencies within each species. We assumed one state per element and independence across elements. Convolving the count-weighted charge distributions gives the probability $q$ of a zero total charge.

Two additional scores are $qp$ for element and stop decisions and
\begin{equation}
 q\exp\!\left[-\tfrac12\left\{\left(\frac{\log(M_{\rm end}/c)}{\sigma_m}\right)^2+\left(\frac{\log(\hat{V}/V)}{\sigma_v}\right)^2\right\}\right]
\end{equation}
for element, count and stop decisions. For an element we take the maximum over counts, for a count its own score, and for stop the current formula. A missing prior gives zero evidence. We fitted one nonnegative coefficient per score by the same regularized logistic objective using 19,012 true and mass-matched substitute last-element pairs admitting a neutral true formula. The first fit uses the midpoint mass. The second uses the recorded training density with the quantized volume. We set $\sigma_m$ to the median absolute log ratio of encoded to recorded training density divided by the standard normal 75th percentile.

We used a deterministic split by reduced formula to reserve 96 training formulas for volume calibration and diagnostics. We excluded all occurrences of these formulas from the volume regression. On the other 26,805 rows we regressed volume per atom on atomic fractions by positive least squares with a unit ridge penalty toward the mean volume per atom. Summing the 94 elemental coefficients times their counts gives an unscaled volume. We multiplied this by the geometric mean ratio of relaxed to unscaled volume on the 70 valid converged cells among the first 72 reserved formulas. The log ratios' sample standard deviation gives $\sigma_v$. We used the first row of each formula, with the placement and relaxation criteria in Section~S4 except for the density test. The last 24 formulas served only as diagnostics. These fits are shared across training seeds.

\textbf{Selection.} We tested guidance settings at 1.5, 2, 3, 5, 6.317, 8, 10, 13, 16 and 20~\densunit. We assessed the two additional scores together by sampling with and without them. On seed 0, we required higher unedited strict chemistry pass rates and strict yield at the four lowest requests, with no decrease in the overall density hit rate. Both gains had to persist on average across three seeds. For the four lowest requests and for all ten, we also required no deterioration in the unedited hit rate, either unedited density error metric or strict yield after paired search. We ranked qualifying settings in the prespecified order of calibrated volume, unscaled volume and mass precision alone. Calibrated volume met the criteria and was selected. The separate common oxidation-state table used in scoring did not enter any fit, token decision or count edit.

\begin{table}[H]\centering\footnotesize\setlength{\tabcolsep}{2pt}
\caption{\textbf{Development comparisons at the ten densities used for selection.} Each row summarizes 7,680 attempts (four batches of 64 per request per replicate). Values are means $\pm$ sample SD across three replicates. Hits fall within 10\% of the request. In \textbf{a}, strict chemistry is the percentage of all attempts passing the three screens and common-state charge balance, regardless of density or repetition. In \textbf{b}, yield counts distinct in-band formulas per batch passing three screens. Strict yield adds common-state charge balance. MAE and best-of-16 errors use \densunit. Paired search includes single edits.}\label{si:development}
\begin{tabular*}{\linewidth}{@{\extracolsep{\fill}}lrr@{}}
\toprule
\multicolumn{3}{@{}l}{\textbf{a}\quad Unedited proposals on the development requests}\\[2pt]
Model & Density hits (\%) & Strict chemistry passes (\%)\\
\midrule
Density conditioning (matched) & $43.01\pm0.43$ & $17.99\pm1.33$\\
With remaining-mass feedback & $84.95\pm2.80$ & $12.54\pm0.44$\\
MatTune (revised) & $88.54\pm1.34$ & $40.31\pm0.10$\\
\bottomrule
\end{tabular*}\par\medskip
\begin{tabular*}{\linewidth}{@{\extracolsep{\fill}}llrrrrr@{}}
\toprule
\multicolumn{7}{@{}l}{\textbf{b}\quad Complete generators under the same count search}\\[2pt]
Generator & Search & Hits (\%) & Yield/64 & Strict/64 & MAE & Best of 16\\
\midrule
MatTune (original) & None & $42.02\pm0.39$ & $10.99\pm0.30$ & $4.60\pm0.16$ & $1.4111\pm0.0210$ & $0.1232\pm0.0091$\\
MatTune (revised) & None & $88.54\pm1.34$ & $34.26\pm0.73$ & $23.63\pm0.26$ & $0.4083\pm0.0212$ & $0.0148\pm0.0025$\\
\piModel & None & $65.36\pm0.86$ & $15.58\pm0.72$ & $7.14\pm0.36$ & $0.6379\pm0.0051$ & $0.0583\pm0.0056$\\
\addlinespace[2pt]
MatTune (original) & Single & $59.88\pm0.39$ & $23.47\pm0.17$ & $7.36\pm0.25$ & $1.1413\pm0.0250$ & $0.0876\pm0.0070$\\
MatTune (revised) & Single & $91.56\pm1.15$ & $37.58\pm0.73$ & $24.53\pm0.43$ & $0.3784\pm0.0186$ & $0.0141\pm0.0023$\\
\piModel & Single & $75.35\pm0.71$ & $23.08\pm0.50$ & $9.00\pm0.22$ & $0.5588\pm0.0042$ & $0.0485\pm0.0064$\\
\addlinespace[2pt]
MatTune (original) & Paired & $66.05\pm0.49$ & $27.97\pm0.09$ & $8.81\pm0.39$ & $1.0959\pm0.0264$ & $0.0832\pm0.0049$\\
MatTune (revised) & Paired & $92.76\pm1.04$ & $39.43\pm0.51$ & $25.02\pm0.31$ & $0.3658\pm0.0198$ & $0.0136\pm0.0021$\\
\piModel & Paired & $81.16\pm0.52$ & $27.68\pm0.36$ & $10.77\pm0.30$ & $0.5296\pm0.0038$ & $0.0431\pm0.0045$\\
\bottomrule
\end{tabular*}
\end{table}

\textbf{Interpretation.} The first two rows of Table~\ref{si:development}a isolate remaining-mass feedback using two models trained for 6,000 steps on the same Apple GPU backend (MPS). This change increased density accuracy but reduced the fraction passing strict chemistry. The revised model also incorporates chemical weighting and guidance, so its results reflect several changes together. Panel~b uses the original density-conditioned checkpoints trained with CUDA as a historical reference. We used these ten requests for model development and evaluated the selected model at ten new densities in Section~S2.

\section{Validation at ten density requests}

We fixed the requests, checkpoints and scoring rules before sampling. Each generator received four batches of 64 attempts per request and replicate. We retained failures and repeats without redrawing. For MatTune we used three independent training seeds $s=0,1,2$. For \piModel{} we used three sampling streams of one released 61,613,568-parameter checkpoint (\texttt{c-bone/CrystaLLM-pi\_density}).

\textbf{MatTune sampling.} We drew tokens from the full grammar-masked softmax at temperature 1 without top-$k$ or top-$p$ filtering. Each proposal ends with a stop token after one to six distinct elements, with counts from 1 to 16. We used NumPy random streams 927181 for development and 929401 for validation, combining each with the training seed and the eight little-endian bytes of the requested density in double precision. The resulting generator supplied one PyTorch seed per batch.

\textbf{\piModel{} sampling.} The level-1 prompt used density divided by 25.494, rounded to four decimals, and a second condition of zero. Sampling used temperature 1, top-$k$ 15, top-$p$ 0.95 and a length limit of 1,024 tokens. We reconstructed element counts from the parsed sites without reducing the cell to a primitive cell. Both generators used FP32 with PyTorch 2.13.0.

\textbf{Uncertainty.} The primary endpoint was the difference in unedited strict chemistry pass rates at the first four requests in Table~\ref{si:raw}. We resampled four batches with replacement independently within each generator, request and replicate. The 2.5th and 97.5th percentiles of 10,000 differences gave a conditional 95\% interval. At these requests MatTune passed on 1,940/3,072 attempts versus 1,569/3,072 for \piModel{}, a difference of 12.08 percentage points (9.90 to 14.26). Across all requests, 3,458/7,680 (45.03\%) versus 2,083/7,680 (27.12\%) gave a descriptive difference of 17.90 points (16.82 to 18.95). These intervals quantify batch variation at fixed requests and weights. For both the four lowest requests and all ten, we also required MatTune to achieve a higher unedited hit rate, lower unedited mean absolute error and higher strict yield before and after paired search than \piModel{}.
\begingroup
\setlength{\intextsep}{7pt}\renewcommand{\arraystretch}{1}
\begin{table}[H]\centering\fontsize{8.5}{10.5}\selectfont\setlength{\tabcolsep}{2.5pt}
\caption{\textbf{Unedited outcomes by request.} Each row covers 768 attempts. Failures (F) and within-batch repeats among screened in-band formulas (D) are counts. Hits, three-screen passes (C) and strict passes (C$^+$) are percentages of attempts. C and C$^+$ ignore density. Y and Y$^+$ count distinct in-band formulas per 64 passing the corresponding screens. Requested density, decoded MAE and mean minimum error per 16 (Best) use \densunit.}\label{si:raw}
\begin{tabular*}{\linewidth}{@{\extracolsep{\fill}}lrrrrrrrrrr@{}}
\toprule
Generator & $\rho^\star$ & F & D & Hits & C & C$^+$ & Y & Y$^+$ & MAE & Best\\ \midrule
MatTune & 1.625 & 1 & 38 & 85.16 & 66.41 & 52.34 & 34.75 & 27.83 & 0.0858 & 0.0035\\
 & 2.25 & 2 & 29 & 90.10 & 78.65 & 62.50 & 44.00 & 35.00 & 0.0863 & 0.0036\\
 & 3.25 & 1 & 26 & 94.92 & 85.55 & 71.88 & 50.50 & 42.75 & 0.0865 & 0.0052\\
 & 4.75 & 0 & 9 & 93.88 & 85.81 & 65.89 & 51.67 & 40.25 & 0.1479 & 0.0068\\
 & 5.35 & 1 & 10 & 94.40 & 86.46 & 65.23 & 51.83 & 40.00 & 0.1519 & 0.0056\\
 & 6.75 & 2 & 18 & 93.75 & 84.77 & 61.46 & 50.67 & 37.08 & 0.2038 & 0.0086\\
 & 8.5 & 0 & 31 & 93.49 & 76.69 & 47.66 & 44.42 & 28.00 & 0.2689 & 0.0126\\
 & 11 & 3 & 11 & 87.37 & 49.74 & 20.83 & 27.58 & 12.25 & 0.4695 & 0.0193\\
 & 15 & 5 & 4 & 79.43 & 23.83 & 2.47 & 13.42 & 1.50 & 0.9555 & 0.0290\\
 & 19 & 7 & 3 & 82.68 & 10.55 & 0.00 & 5.75 & 0.00 & 1.0471 & 0.0358\\
\midrule
\piModel & 1.625 & 2 & 3 & 21.35 & 54.43 & 37.50 & 8.25 & 6.00 & 0.5325 & 0.0466\\
 & 2.25 & 0 & 4 & 39.06 & 75.13 & 51.04 & 18.67 & 12.50 & 0.3917 & 0.0347\\
 & 3.25 & 0 & 2 & 52.86 & 84.77 & 59.51 & 29.67 & 20.92 & 0.3765 & 0.0305\\
 & 4.75 & 1 & 1 & 64.71 & 78.52 & 56.25 & 34.33 & 26.00 & 0.4396 & 0.0355\\
 & 5.35 & 0 & 0 & 68.75 & 72.27 & 42.32 & 34.00 & 20.92 & 0.4423 & 0.0366\\
 & 6.75 & 0 & 0 & 79.17 & 57.94 & 16.80 & 31.00 & 8.92 & 0.4331 & 0.0382\\
 & 8.5 & 0 & 1 & 84.11 & 40.63 & 6.90 & 22.08 & 3.83 & 0.5054 & 0.0434\\
 & 11 & 0 & 0 & 86.85 & 16.41 & 0.78 & 8.75 & 0.33 & 0.6069 & 0.0498\\
 & 15 & 1 & 1 & 70.96 & 8.85 & 0.13 & 3.83 & 0.00 & 1.1675 & 0.0967\\
 & 19 & 0 & 0 & 83.20 & 2.73 & 0.00 & 0.75 & 0.00 & 1.0412 & 0.0696\\
\bottomrule
\end{tabular*}
\end{table}
\begin{table}[H]\centering\fontsize{8.5}{10.5}\selectfont\setlength{\tabcolsep}{2.5pt}
\caption{\textbf{Outcomes by replicate and search.} Each row covers 2,560 attempts. Rates and errors give equal weight to each request. Column definitions follow Table~\ref{si:raw}. The paired stage includes single-count search.}\label{si:rep}
\begin{tabular*}{\linewidth}{@{\extracolsep{\fill}}llrrrrrrrrrr@{}}
\toprule
Generator & Search & $s$ & F & D & Hits & C & C$^+$ & Y & Y$^+$ & MAE & Best\\ \midrule
MatTune & None & 0 & 7 & 63 & 89.30 & 65.16 & 45.12 & 37.23 & 26.23 & 0.3480 & 0.0159\\
 &  & 1 & 5 & 58 & 89.61 & 62.97 & 43.91 & 36.35 & 25.75 & 0.3449 & 0.0123\\
 &  & 2 & 10 & 58 & 89.65 & 66.41 & 46.05 & 38.80 & 27.43 & 0.3581 & 0.0108\\
 & Single & 0 & 7 & 64 & 93.36 & 68.52 & 45.59 & 41.05 & 27.35 & 0.3087 & 0.0144\\
 &  & 1 & 5 & 61 & 92.77 & 66.05 & 44.73 & 39.70 & 26.93 & 0.3165 & 0.0118\\
 &  & 2 & 10 & 58 & 92.58 & 68.87 & 46.45 & 41.73 & 28.20 & 0.3299 & 0.0100\\
 & Paired & 0 & 7 & 66 & 94.34 & 70.43 & 46.25 & 42.60 & 27.85 & 0.2979 & 0.0143\\
 &  & 1 & 5 & 62 & 93.52 & 68.36 & 45.39 & 41.45 & 27.45 & 0.3083 & 0.0113\\
 &  & 2 & 10 & 59 & 93.71 & 71.05 & 46.68 & 43.53 & 28.43 & 0.3165 & 0.0096\\
\midrule
\piModel & None & 0 & 2 & 2 & 65.27 & 49.61 & 28.28 & 19.60 & 10.68 & 0.5831 & 0.0511\\
 &  & 1 & 0 & 7 & 65.08 & 49.06 & 26.25 & 18.95 & 9.55 & 0.6127 & 0.0481\\
 &  & 2 & 2 & 3 & 64.96 & 48.83 & 26.84 & 18.85 & 9.60 & 0.5853 & 0.0452\\
 & Single & 0 & 2 & 2 & 76.76 & 54.41 & 25.39 & 27.88 & 12.55 & 0.4925 & 0.0412\\
 &  & 1 & 0 & 10 & 77.03 & 53.79 & 22.85 & 27.78 & 11.30 & 0.5218 & 0.0369\\
 &  & 2 & 2 & 7 & 76.29 & 53.09 & 23.32 & 27.03 & 11.33 & 0.5053 & 0.0349\\
 & Paired & 0 & 2 & 4 & 83.01 & 57.23 & 25.43 & 33.25 & 14.55 & 0.4621 & 0.0366\\
 &  & 1 & 0 & 12 & 83.01 & 55.86 & 22.66 & 32.45 & 12.70 & 0.4919 & 0.0321\\
 &  & 2 & 2 & 11 & 82.03 & 55.23 & 23.87 & 31.70 & 13.40 & 0.4801 & 0.0316\\
\bottomrule
\end{tabular*}
\end{table}
\endgroup
Every group of 16 contained a decoded proposal.
\section{Count search and computational workload}

For both generators, Algorithm~1 in the main text uses the original counts and cell for each proposed move. We discard nonpositive counts and test volume per atom and density before requesting chemical checks. We sort candidates by absolute density error, sum of absolute count changes and finally the alphabetically ordered list of (element, signed change) pairs. The first candidate passing the screens is accepted. An improvement must exceed $10^{-12}$~\densunit. A qualifying incumbent ends the search. We do not impose the token limits on the edited counts.
\begin{table}[H]\centering\footnotesize\setlength{\tabcolsep}{2.5pt}
\caption{\textbf{Effect of count search by request.} Each entry gives the single-count result followed by the result with paired fallback. Units and denominators follow Table~\ref{si:raw}. Failures are unchanged.}\label{si:edit}
\begin{tabular*}{\linewidth}{@{\extracolsep{\fill}}lrrrrrrr@{}}
\toprule
Generator & $\rho^\star$ & D & Hits & Y & Y$^+$ & MAE & Best\\ \midrule
MatTune & 1.625 & 38/41 & 90.89/93.36 & 41.08/44.92 & 29.83/31.42 & 0.0702/0.0646 & 0.0027/0.0026\\
 & 2.25 & 31/31 & 94.53/95.31 & 47.83/49.08 & 36.42/37.17 & 0.0704/0.0682 & 0.0033/0.0033\\
 & 3.25 & 27/27 & 98.44/99.09 & 53.83/54.92 & 44.33/45.00 & 0.0674/0.0653 & 0.0052/0.0049\\
 & 4.75 & 9/9 & 96.88/98.05 & 55.25/57.08 & 41.67/42.25 & 0.1220/0.1160 & 0.0066/0.0060\\
 & 5.35 & 10/10 & 98.31/98.57 & 55.33/56.58 & 41.17/41.25 & 0.1268/0.1230 & 0.0052/0.0051\\
 & 6.75 & 19/19 & 97.40/97.66 & 53.67/54.50 & 37.83/37.92 & 0.1631/0.1602 & 0.0074/0.0073\\
 & 8.5 & 31/31 & 96.22/96.88 & 47.33/48.75 & 28.75/29.00 & 0.2313/0.2233 & 0.0119/0.0118\\
 & 11 & 11/12 & 91.67/92.97 & 31.58/34.00 & 13.00/13.08 & 0.3915/0.3714 & 0.0178/0.0171\\
 & 15 & 4/4 & 81.51/82.68 & 15.58/17.75 & 1.92/2.00 & 0.9071/0.8704 & 0.0248/0.0237\\
 & 19 & 3/3 & 83.20/83.98 & 6.75/7.67 & 0.00/0.00 & 1.0339/1.0134 & 0.0358/0.0354\\
\midrule
\piModel & 1.625 & 6/9 & 32.55/51.56 & 15.42/28.08 & 8.50/15.33 & 0.4437/0.3890 & 0.0311/0.0143\\
 & 2.25 & 6/7 & 59.90/75.91 & 33.42/44.50 & 16.67/22.67 & 0.2927/0.2418 & 0.0169/0.0106\\
 & 3.25 & 2/2 & 79.82/89.32 & 48.00/54.50 & 25.08/28.08 & 0.2402/0.2025 & 0.0141/0.0112\\
 & 4.75 & 1/1 & 86.07/90.76 & 49.33/53.25 & 28.67/29.83 & 0.2935/0.2611 & 0.0179/0.0143\\
 & 5.35 & 1/3 & 83.98/88.54 & 44.83/48.50 & 23.17/24.33 & 0.3211/0.2965 & 0.0226/0.0215\\
 & 6.75 & 0/0 & 88.15/90.10 & 38.33/40.75 & 10.42/10.50 & 0.3548/0.3380 & 0.0267/0.0256\\
 & 8.5 & 1/1 & 89.84/91.41 & 27.00/29.42 & 4.25/4.25 & 0.4320/0.4140 & 0.0375/0.0374\\
 & 11 & 0/0 & 89.45/90.23 & 12.50/14.83 & 0.50/0.50 & 0.5626/0.5448 & 0.0476/0.0433\\
 & 15 & 2/2 & 73.44/74.35 & 5.58/7.50 & 0.00/0.00 & 1.1005/1.0805 & 0.0927/0.0896\\
 & 19 & 0/2 & 83.72/84.64 & 1.17/3.33 & 0.00/0.00 & 1.0239/1.0123 & 0.0696/0.0669\\
\bottomrule
\end{tabular*}
\end{table}
\begin{table}[H]\centering\footnotesize
\caption{\textbf{Additional work over 7,680 attempts per generator.} Alternatives count positive-count assignments examined. Chemistry requests include cache hits. The paired column counts only the extra work after single-count search.}\label{si:work}
\begin{tabular*}{\linewidth}{@{\extracolsep{\fill}}llrrr@{}}
\toprule
Generator & Quantity & Single & Additional paired & Total\\ \midrule
MatTune & Alternatives & 29,026 & 70,029 & 99,055\\
& Chemistry requests & 2,775 & 4,819 & 7,594\\
\piModel & Alternatives & 57,785 & 132,931 & 190,716\\
& Chemistry requests & 12,815 & 19,367 & 32,182\\
\bottomrule
\end{tabular*}
\end{table}

The number of alternatives depends on which proposals still require search, how many distinct species they contain and which counts can be decreased. The totals exclude the work of sampling, including MatTune's evaluation of possible completions and the generation of atomic sites by \piModel{}. Timing records covered different operations for the two generators, so we compare proposal budgets and search counts only.

\Needspace{5\baselineskip}
An edit can move an existing strict pass into the density band while other formulas lose common-state balance. For example, \piModel{} supplied 2,083 strict passes before correction and 1,842 after paired search, counting all attempts without a density test. Its distinct strict in-band yield nevertheless rose from 9.94 to 13.55 per batch. The additional charge check does not guide the search.

\section{Density retention after structural relaxation}

We examined unedited proposals on the development requests 3, 5 and 8~\densunit, separately from the validation in Section~S2. We selected the first strict in-band formula in each batch of 64, with four batches per replicate and three replicates. All 36 slots per generator were filled. Each slot supplied a composition and cell without any ranking by energy or replacement after relaxation.

\textbf{Shared placement.} We placed atoms in decreasing order of covalent radius, breaking ties by element symbol. The first atom occupied the origin. For each subsequent atom we drew 512 uniform fractional positions and maximized the minimum periodic distance to a placed atom divided by the sum of their radii. We also retained the native positions for the same 36 \piModel{} proposals as a separate control.

\textbf{Relaxation.} We relaxed atomic positions and cell vectors at zero external pressure with CHGNet weights 0.3.0 (package 0.4.2) and ASE 3.29.0 BFGS for up to 200 steps. Retention required a finite endpoint, maximum generalized force below $0.05$~eV/\AA, minimum periodic distance of at least $0.5$~\AA{} and final density within 10\% of the request. We computed final density from the unchanged mass and relaxed cell volume.

\begin{table}[H]\centering\footnotesize
\caption{\textbf{Retention by starting positions.} Each row covers 36 slots. All completed and passed the distance check. Converged and in-band counts are marginal. The three request columns and three replicate columns each partition the retained total into groups of 12 slots.}\label{si:relax}
\setlength{\tabcolsep}{2pt}
\begin{tabular*}{\linewidth}{@{\extracolsep{\fill}}llrr*{7}{r}@{}}
\toprule
 & & & & \multicolumn{3}{c}{Request (\densunit)} & \multicolumn{3}{c}{Replicate} & \\
\cmidrule(lr){5-7}\cmidrule(lr){8-10}
Generator & Placement & Converged & In band & 3 & 5 & 8 & 0 & 1 & 2 & Retained\\ \midrule
MatTune & Maximin & 34 & 19 & 7 & 7 & 4 & 8 & 5 & 5 & 18\\
\piModel & Maximin & 32 & 26 & 7 & 8 & 8 & 5 & 9 & 9 & 23\\
\piModel & Native & 36 & 36 & 12 & 12 & 12 & 12 & 12 & 12 & 36\\
\midrule
MatTune & Transfer & 34 & 21 & 8 & 7 & 5 & 9 & 6 & 5 & 20\\
\piModel & Transfer & 33 & 30 & 9 & 9 & 9 & 6 & 11 & 10 & 27\\
\bottomrule
\end{tabular*}
\end{table}

\textbf{Exploratory site transfer.} We tested whether a training structure could provide more suitable starting positions. We excluded identical reduced formulas and matched species multiplicities after optional diagonal replication of each donor. Within equal counts we mapped species by electronegativity, radius and symbol. We minimized the sum of the atom-weighted mean squared log ratios of covalent radii and electronegativities and the mean squared log principal stretch between lattices.

For the closest donor we estimated isotropic expansion from the geometric mean change in the sum of neighboring covalent radii over nearest contacts. We scaled the donor volume by the cube of this factor. We transferred fractional positions to the unchanged generated cell only if the corresponding predicted density fell in the requested band. Otherwise we retained the maximin placement. We made this choice before relaxation and allowed no retries.

Replicate 0 was the pilot for this placement rule and is counted once. In replicates 1 and 2 together, retention changed from 10/24 to 11/24 for MatTune and from 18/24 to 21/24 for reconstructed \piModel{}. The 36 native-site outcomes show the sensitivity of this comparison to initialization. These small development samples do not establish thermodynamic stability or the relaxation behavior of edited compositions.